\documentclass[journal,10pt,letterpaper]{IEEEtran}
\usepackage[T1]{fontenc}
\usepackage{newtxtext}
\usepackage{amsmath,amssymb}
\usepackage{newtxmath}
\usepackage{microtype}
\usepackage{graphicx,booktabs,array,multirow}
\usepackage{xcolor}
\usepackage{cite}
\usepackage{url}
\usepackage[hidelinks,pdfencoding=auto]{hyperref}
\definecolor{sourceink}{HTML}{184E75}
\newcommand{\source}[2]{\href{#1}{\textcolor{sourceink}{#2}}}
\hypersetup{pdftitle={Bounding Observation Reuse in Feedback-Free Air-to-Ground Cooperative Perception},pdfauthor={Yangxiao Zhu, Zhibin Gao, Changjin Yang, Zhenpu Zhang, Haotong Yang, Jiajing Lan},pdfsubject={Cooperative perception and communication scheduling},pdfkeywords={air-to-ground, LiDAR, cooperative perception, communication scheduling}}
\newcommand{\APf}{\ensuremath{\mathrm{AP}_{50}}}
\newcommand{\APs}{\ensuremath{\mathrm{AP}_{70}}}

\newcommand{\Om}{\mathcal{O}}
\newcommand{\Recv}{\mathcal{R}}

\newcommand{\APpair}{\APf/\APs}
\newcommand{\fignote}[1]{\par\smallskip\noindent\parbox{\linewidth}{\footnotesize #1}}
\newcommand{\datamainrows}{%
V2U4Real & Where2comm & 40.25/23.47 & 47.05/36.73 & 37.46/32.10 & 56.83/46.81 & 54.85/45.21 & 88.37 & 54.10 & 38.78 \\
 & DSRC & 39.02/27.41 & 46.70/40.06 & 43.54/38.87 & 60.75/52.34 & 59.11/51.19 & 87.38 & 56.56 & 35.27 \\
 & CoAlign & 42.15/30.62 & 49.63/41.34 & 42.52/37.86 & 61.30/54.30 & 59.87/52.96 & 87.12 & 51.09 & 41.35 \\
 & \emph{Aggregate} & 40.47/27.17 & 47.80/39.38 & 41.17/36.28 & 59.63/51.15 & 57.94/49.79 & 87.62 & 53.92 & 38.47 \\
\midrule
OPV2V-Air & Where2comm & 19.47/9.65 & 27.69/22.77 & 40.88/28.58 & 41.56/29.03 & 41.42/28.97 & 55.13 & 33.81 & 38.68 \\
 & DSRC & 35.24/22.68 & 41.85/36.80 & 46.86/35.44 & 49.51/36.39 & 49.17/36.33 & 159.01 & 111.83 & 29.67 \\
 & CoAlign & 30.65/21.31 & 42.80/35.88 & 48.90/36.96 & 49.83/37.63 & 49.74/37.60 & 93.89 & 62.53 & 33.41 \\
 & \emph{Aggregate} & 28.45/17.88 & 37.45/31.82 & 45.55/33.66 & 46.97/34.35 & 46.78/34.30 & 102.68 & 69.39 & 32.42 \\
}

\newcommand{\datageometry}{%
V2U4Real & Full reporting & 87.62 & 0.00\% & 59.63/51.15 & 177.85 & 0.00\% & 59.63/51.15 \\
 & No historical reuse & 66.07 & 24.59\% & 59.05/50.74 & 138.03 & 22.39\% & 59.04/50.65 \\
 & No second use & 54.70 & 37.57\% & 57.98/49.81 & 113.72 & 36.06\% & 58.00/49.86 \\
 & No reservation & 55.87 & 36.24\% & 57.96/49.85 & 116.87 & 34.29\% & 57.96/49.85 \\
 & \textbf{Proposed} & 53.92 & 38.47\% & 57.94/49.79 & 112.20 & 36.92\% & 58.03/49.91 \\
\midrule
OPV2V-Air & Full reporting & 102.68 & 0.00\% & 46.97/34.35 & 215.31 & 0.00\% & 46.97/34.35 \\
 & No historical reuse & 81.08 & 21.04\% & 46.86/34.30 & 175.10 & 18.67\% & 46.86/34.32 \\
 & No second use & 69.79 & 32.03\% & 46.76/34.31 & 150.00 & 30.33\% & 46.78/34.31 \\
 & No reservation & 70.12 & 31.71\% & 46.77/34.31 & 151.48 & 29.64\% & 46.77/34.31 \\
 & \textbf{Proposed} & 69.39 & 32.42\% & 46.78/34.30 & 149.10 & 30.75\% & 46.79/34.31 \\
}

\newcommand{\datasensorrows}{%
Raw intensity & 19.55 & 11.93 & 38.98 & 45.67 & 45.63 \\
Intensity remap & 45.04 & 29.71 & 34.03 & 45.96 & 45.91 \\
Local height & 33.21 & 22.01 & 33.71 & 45.85 & 45.78 \\
Adaptive history & 102.68 & 69.39 & 32.42 & 46.97 & 46.78 \\
}

\newcommand{\datapairrows}{%
Validation & 0.50 & 2,842 & 71.21 & 70.38 & 64.00 \\
 & 0.70 & 2,842 & 42.76 & 42.30 & 38.37 \\
\midrule
Transfer & 0.50 & 7,275 & 50.92 & 50.92 & 22.51 \\
 & 0.70 & 7,275 & 14.32 & 14.32 & 5.53 \\
}

\newcommand{\dataimpactrows}{%
Validation & 0.50 & Sent & $+11.28$ & $+14.43$ & $+7.63$ & $+11.51$ \\
 &  & Omitted & $+4.03$ & $+10.95$ & $+4.65$ & $+11.94$ \\
 & 0.70 & Sent & $+5.47$ & $+20.23$ & $+4.19$ & $+14.95$ \\
 &  & Omitted & $+1.90$ & $+13.08$ & $+2.19$ & $+14.40$ \\
\midrule
Transfer & 0.50 & Sent & $+5.74$ & $+4.42$ & $+4.32$ & $+2.61$ \\
 &  & Omitted & $+2.15$ & $+2.59$ & $+2.26$ & $+2.81$ \\
 & 0.70 & Sent & $+3.61$ & $+6.55$ & $+2.74$ & $+4.18$ \\
 &  & Omitted & $+0.80$ & $+3.95$ & $+0.81$ & $+4.26$ \\
}

\newcommand{\datavariants}{%
No scan support & 58.79 & 58.17 & 49.91 & 71.43 & 46.75 & 34.31 \\
No solid angle & 54.40 & 57.91 & 49.83 & 69.06 & 46.77 & 34.32 \\
No range term & 53.61 & 57.96 & 49.87 & 69.35 & 46.74 & 34.30 \\
\midrule
Score only & 58.91 & 58.12 & 49.95 & 73.85 & 46.78 & 34.34 \\
\midrule
\textbf{Proposed} & 53.92 & 57.94 & 49.79 & 69.39 & 46.78 & 34.30 \\
}

\newcommand{\datapolicies}{%
Full reporting & 87.62 & 59.63/51.15 & 0.00\% & 102.68 & 46.97/34.35 & 0.00\% \\
Paced by size & 53.85 & 57.98/50.07 & 89.76\% & 65.21 & 46.64/34.24 & 94.56\% \\
Whole-report accounting & 52.38 & 57.75/49.72 & 46.86\% & 67.04 & 46.73/34.29 & 53.43\% \\
Bounded pacing & 58.39 & 58.18/50.06 & 0.00\% & 72.66 & 46.77/34.32 & 0.00\% \\
Calibrated Equal & 55.80 & 58.20/50.02 & 0.00\% & 69.99 & 46.76/34.31 & 0.00\% \\
\midrule
\textbf{Proposed} & 53.92 & 57.94/49.79 & 0.00\% & 69.39 & 46.78/34.30 & 0.00\% \\
}

\begin{document}
\title{Bounding Observation Reuse in Feedback-Free Air-to-Ground Cooperative Perception}
\author{Yangxiao~Zhu, Zhibin~Gao\textsuperscript{*}, Changjin~Yang, Zhenpu~Zhang, Haotong~Yang, and Jiajing~Lan%
\thanks{Yangxiao Zhu, Zhibin Gao, Changjin Yang, Zhenpu Zhang, and Haotong Yang are with the Navigation College, Jimei University, Xiamen, China (\href{mailto:202512861054@jmu.edu.cn}{202512861054@jmu.edu.cn}, \href{mailto:gaozhibin@jmu.edu.cn}{gaozhibin@jmu.edu.cn}, \href{mailto:yang045019@163.com}{yang045019@163.com}, \href{mailto:zp_zhang@jmu.edu.cn}{zp\_zhang@jmu.edu.cn}, and \href{mailto:1329227277@qq.com}{1329227277@qq.com}, respectively).}%
\thanks{Jiajing Lan is with the School of Ocean Information Engineering, Jimei University, Xiamen, China (\href{mailto:202421303051@jmu.edu.cn}{202421303051@jmu.edu.cn}).}%
\thanks{\textsuperscript{*}Zhibin Gao is the corresponding author.}}

\maketitle
\frenchspacing
\begin{abstract}
An unmanned aerial vehicle (UAV) may repeatedly detect a car hidden from a ground vehicle. Without feedback, the UAV cannot tell which detections reached the vehicle and survived fusion. Our scheduler limits how much observation weight each unconfirmed detection can offset when the UAV skips later reports. The remaining weight consumes a budget shared across frames. With one-to-one matching over two opportunities, spending the earliest expiring allowance first gives the exact worst-case net omission cost for a fixed transmission history. We test three frozen LiDAR detectors with a common receiver on 2,474 V2U4Real validation pairs and 5,808 OPV2V-Air pairs. In the original format, the scheduler reduces attempted application-layer bytes by 38.47\% and 32.42\%, respectively, relative to sending every eligible report. With timely delivery, mean bird's-eye-view average precision at an intersection-over-union threshold of 0.50 falls by 1.68 and 0.19 percentage points. With budget reservation fixed, historical reuse adds 13.87 and 11.39 percentage points to the savings rates.
\end{abstract}


\section{Introduction}
\label{sec:intro}
\IEEEPARstart{U}{nmanned} aerial vehicles (UAVs) provide an overhead view of road traffic~\cite{roadmon}. Cooperative perception extends a vehicle's field of view by sharing observations~\cite{systematic}.

\begin{figure*}[t]
 \centering
 \includegraphics[width=\textwidth]{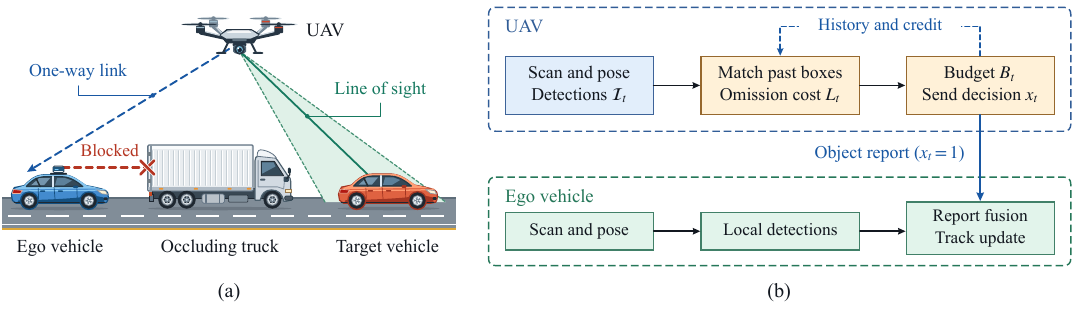}
 \caption{Air-to-ground cooperative perception. (a) The UAV can see a vehicle hidden from the ground sensor. (b) The UAV records each transmission attempt. The vehicle fuses arriving reports with its own observations and sends no feedback.}
 \label{fig:overview}
\end{figure*}

In Fig.~\ref{fig:overview}(a), a truck blocks the vehicle's view of a target visible to the UAV. If the target barely moves, successive reports consume bandwidth to convey nearly identical detections.

A new report may add little if the receiver already tracks the target. If the earlier report was lost or the receiver rejected the detection, a repeat may reveal the target for the first time. Without feedback, the UAV risks skipping several reports on the strength of one unconfirmed detection.

How much traffic can the UAV save while limiting its reliance on each detection? In Fig.~\ref{fig:overview}(b), the UAV assigns each detection an allowance at transmission. When it skips a report, matching detections offset part of the current weight. The remainder consumes a shared budget. Any unused allowance carries over to the next eligible opportunity.

Our contributions are threefold.
\begin{enumerate}
\item We bound cumulative uncovered weight for any subset of unavailable detections. With two opportunities and one-to-one matching, the UAV computes the exact worst-case net omission cost for a fixed transmission history from its own data.
\item Our online heuristic can reserve budget for longer reports. An offline dynamic program gives a lower bound on transmitted bytes under the same constraint.
\item We isolate savings from historical reuse and reservation in two report formats with fixed detectors and receiver. In the original format, we measure how changing one report affects true and false positives.

\end{enumerate}

\section{Related Work}
\label{sec:related}
\subsection{Scheduling in air--ground cooperation}
In request-driven sensing, a UAV can reposition itself and return a fused result to the requesting vehicle~\cite{reliable}. Other systems jointly select agents and update intervals~\cite{aerial} or coordinate UAV trajectories and task placement to balance sensing error against delay~\cite{fuse}. SchedCP selects transmitters using channel conditions and semantic information~\cite{uplink}. Edge nodes can allocate bandwidth among cooperating vehicles~\cite{edge}. Lu \emph{et al.}~\cite{compress} jointly optimize compression, offloading and transmit power. For each report format, we fix the observations and recipient and study when to transmit without knowing the outcome of earlier attempts.\looseness=-1\relax

\subsection{Object selection and report suppression}
Delooz \emph{et al.}~\cite{delooz} evaluate rules for suppressing redundant object updates. Masuda \emph{et al.}~\cite{idcp} identify connected vehicles visually to avoid reporting them. To limit the overhead of frequent short packets, Thandavarayan \emph{et al.}~\cite{scalable} combine motion triggers with redundancy control and look-ahead grouping.\looseness=-1\relax

Select2comm filters frames according to traffic dynamics and masks features at multiple scales~\cite{selectframe}. Figueiredo \emph{et al.}~\cite{dev} prioritize objects by their deviations from states predicted since the last transmission. He \emph{et al.}~\cite{mmw} schedule transmissions by importance and freshness. Even small prediction errors across successive scans can trace back to a single detection that the receiver never obtained. We limit the cumulative credit that each unconfirmed detection can contribute to later omissions and make one decision for the entire report.

\subsection{Information exchange and receiver fusion}
The fusion stage determines what the agents transmit~\cite{systematic}. Select2Col selects collaborators and weights features by their spatial and temporal importance~\cite{selectcol}. CPSC and PragComm exploit redundancy across space and time~\cite{cpsc,prag}, while GanCom uses adversarial training to improve feature reconstruction~\cite{gancom}. Point-cloud regions can also be selected by marginal utility per unit price~\cite{cpim}. Our scheduler varies the timing of object reports while keeping field precision fixed.

CoSTFE addresses pose errors and delay~\cite{costfe}. In AccBEV, a channel module adapts to the signal-to-noise ratio to limit feature loss during transmission~\cite{loss}. Association rules determine which detections enter a cooperative track~\cite{twin}. We therefore allow the receiver to retain only a subset of a delivered report.

\subsection{Freshness and uncertainty at the receiver}
Event-triggered estimation accounts for uncertainty after packet loss~\cite{dropping}. In the age-based model of Sun \emph{et al.}~\cite{aoi}, sensor selection and the wait before sampling can be optimized separately. Yet detections in one packet have the same age even if the vehicle retains only one.

\source{https://arxiv.org/abs/2611.02405}{MirrorComm} (Luo et al., 2026) predicts the sender's observations from a shared reconstruction history. \source{https://arxiv.org/abs/2611.36561}{Mirror-JEPA} (Yang et al., 2026) maintains a copy of the receiver's feature state at the sender. Our UAV knows which reports it attempted to send but cannot tell which detections the vehicle kept. It limits how much each unconfirmed detection can offset across later omissions.

\setlength{\abovedisplayskip}{5.5pt plus 2pt minus 1pt}
\setlength{\belowdisplayskip}{5.5pt plus 2pt minus 1pt}
\setlength{\belowdisplayshortskip}{5pt plus 2pt minus 1pt}
\section{Feedback-Free Report Scheduling}
\label{sec:method}
Two limits govern the decision in Fig.~\ref{fig:overview}(b). Each historical detection has a finite allowance for offsetting later observations. A separate budget limits the cumulative net cost of omitted reports.

\subsection{System model}
A UAV sends object reports to a vehicle over a one-way link. At $t=1,\ldots,T$, the UAV knows its light detection and ranging (LiDAR) scans, poses and detections through $t$, and its earlier transmission attempts. It receives no delivery status, vehicle detections or vehicle pose. The vehicle fuses timely reports with its own LiDAR data in a common spatial reference with synchronized timestamps.

Let $\mathcal I_t$ contain the $n_t=|\mathcal I_t|$ eligible detections. The UAV either attempts to send the entire report ($x_t=1$) or remains silent ($x_t=0$), with $x_t=0$ for an empty report. In the original format, an 86-byte header specifies time, pose, and format. Each box adds eight 32-bit floats for its center, dimensions, yaw, and score. Report length and cumulative traffic are
\begin{equation}
 c_t=(86+32n_t)\mathbf{1}\{n_t>0\},\quad
 C_T=\sum_{t=1}^T c_t x_t .
 \label{eq:bytes}
\end{equation}
With $n_t\leq 8$, the original format requires at most 342~bytes per report. We seek to reduce $C_T$, counting unsuccessful attempts in full, subject to an omission limit at every time $T$. No mean byte rate is prescribed.

\subsection{Weighting aerial observations}
\label{sec:geometry}
Two equally confident detections can differ in how much they add to a ground view. We give greater weight to targets that are well sampled from above and far from the estimated receiver.\looseness=-1\relax

Let $s_i$ be the detection score of candidate $i$. To estimate the probability $p_i$ that this candidate is the receiving vehicle itself, a tree ensemble scores its geometry, LiDAR returns, and recent motion. We clip its output $h_i$ to $[10^{-5},1-10^{-5}]$ and compute
\begin{equation}
 o_i=h_i/(1-h_i),\qquad p_i=o_i/(1+\textstyle\sum_j o_j).
 \label{eq:host}
\end{equation}
The unit term in the denominator allows the receiver to be absent. We keep up to eight above-threshold candidates in descending score order, then exclude those with $p_i\geq0.5$. Full reporting uses the same filter.

Let $z_i$ denote the horizontal box center relative to the UAV nadir. Among the other candidates before screening, choose the one with the largest receiver probability $p_j$. Our estimate of the ground viewing distance is
\begin{equation}
 d_i=p_j\|z_i-z_j\|_2+(1-p_j)\|z_i\|_2 .
 \label{eq:range}
\end{equation}
If no other candidate exists, we use $\|z_i\|_2$. The estimate can be inaccurate if the vehicle is far from the nadir or difficult to distinguish from its neighbors.

We divide the oriented footprint into $4\times2$ cells and let $q_i$ be the fraction containing an aerial return. In coordinates normalized by box dimensions, the support window extends to $\pm0.55$ horizontally and from $-0.40$ to $0.65$ vertically. We assign boundary returns to the nearest edge cell. Let $\Omega_i$ sum the solid angles of the cuboid faces oriented toward the sensor, ignoring intervening occluders. The aerial intensity $e_i$, detection weight $w_i$, and report weight $W_t$ are
\begin{equation}
 \begin{aligned}
 e_i&=[s_i(1-p_i)]^2 q_i\Omega_i,\\
 w_i&=d_i e_i,\qquad W_t=\sum_{i\in\mathcal I_t} w_i .
 \end{aligned}
 \label{eq:weight}
\end{equation}
The bound below holds for any nonnegative weights.

\subsection{Short-term association}
A reported detection $r$ can cover observations at the next two opportunities within 205~ms. Silence never extends this lifetime. We use UAV poses to transform earlier reports into the current frame. Between each pair of frames, boxes match if each maximizes the other's bird's-eye-view (BEV) intersection over union (IoU) and that IoU is positive. We break ties by score order, giving one-to-one matches without velocity estimates.

For footprints of areas $A_i,A_r$ with intersection $A_{ir}$, the earlier detection $r$ can cover a portion of the current weight $w_i$ given by
\begin{equation}
 k_{ir}=d_i A_{ir}\min\{e_i/A_i,e_r/A_r\}.
 \label{eq:common}
\end{equation}
We use the current $d_i$ for both observations and set $k_{ir}=0$ for missing, expired, or unattempted matches and for detections at or after $t$. Thus $0\leq k_{ir}\leq w_i$. To avoid counting correlated observations twice, we cap joint coverage at the larger overlap. This can discard information from disjoint parts of two views.

\subsection{Limiting dependence on earlier reports}
\label{sec:bound}
Let $\Recv_T$ collect all detections in reports attempted through $T$ and $\Om_T$ the omitted instants. An unavailable set $E\subseteq\Recv_T$ can include entire lost packets or individual detections rejected in fusion. We count intermittent unavailability for the entire reuse period and hold sender matches fixed as $E$ varies. At $t\in\Om_T$, the uncovered weight is
\begin{equation}
 \ell_t(E)=W_t-\sum_{i\in\mathcal I_t}
                 \max_{r\in\Recv_T\setminus E} k_{ir},
 \label{eq:lost}
\end{equation}
where an empty maximum is zero. The UAV does not observe $E$. For each possible $E$, we deduct $\lambda w_r$ once per unavailable detection, using its weight at transmission. For $0\leq\rho\leq1$ and $\lambda\geq0$, we constrain the worst net omission cost $D_T$ at every prefix $T$
\begin{align}
 D_T&=\max_{E\subseteq\Recv_T}
 \left\{\sum_{t\in\Om_T}\ell_t(E)-\lambda\sum_{r\in E}w_r\right\},
 \label{eq:worst}\\
 D_T&\leq (1-\rho)\sum_{t\leq T}W_t .
 \label{eq:budget}
\end{align}
Adding $\lambda\sum_{r\in E}w_r$ to the right side of~\eqref{eq:budget} bounds cumulative uncovered weight at omissions. Each unavailable detection counts once. This bound is informative only below the total omitted weight $\sum_{t\in\Om_T}W_t$. Higher $\rho$ tightens the constraint and higher $\lambda$ allows more reuse. The bound excludes immediate transmission loss and guarantees neither delivery nor average precision (AP).

Suppose a report contains $A$ and $B$ of weights $1$ and $2$. The next frame contains only $i$ of weight $1$ with $k_{iA}=1$. At $\rho=0.90$ and $\lambda=0.50$, the limit is $0.1(1+2+1)=0.4$. Omitting the second report costs zero if both detections survive and $1-0.5(1+2)=-0.5$ if neither survives. Under whole-report losses the worst cost is zero. Rejecting only $A$ raises it to $1-0.5\times1=0.5$, forcing transmission. Thus $B$ cannot supply credit for a match involving only $A$.

Taking $E=\Recv_T$ gives $\ell_t(E)=W_t$, so every feasible schedule satisfies
\begin{equation}
 \sum_{t\leq T} x_tW_t\ \geq\
 \frac{\rho}{1+\lambda}\sum_{t\leq T}W_t.
 \label{eq:mass}
\end{equation}
For $\rho=0.90$ and $\lambda=0.50$, attempted reports must carry at least 60\% of total observation weight. If no observations overlap, the lower bound rises to 90\%. These percentages concern weight. The corresponding byte counts depend on which reports are sent.

\subsection{Allocating reuse across two observations}
\begin{figure}[t]
 \centering
 \includegraphics[width=\columnwidth]{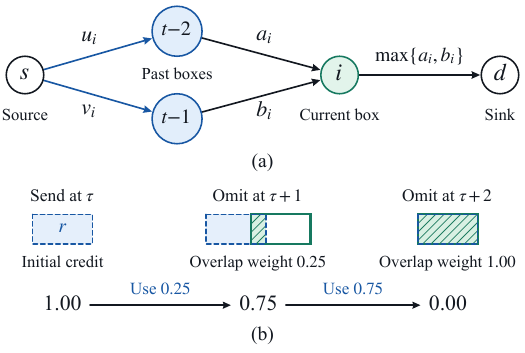}
 \caption{(a) Flow network for one current detection. Edge labels denote capacities. (b) Hatching marks the overlap of one past box (dashed) with each subsequent box (solid). Assuming both omissions are feasible, the two matches use 0.25 and 0.75 units of the initial credit.}
 \label{fig:reuse}
\end{figure}

In Fig.~\ref{fig:reuse}(b), the first match draws 0.25 from a unit allowance. Only 0.75 remains for the next opportunity even if the overlap then reaches one unit.

Subtracting $D_T$ in~\eqref{eq:worst} from the total omitted weight gives the available coverage
\begin{equation}
 \min_E\left\{\lambda\sum_{r\in E}w_r+
  \sum_{t\in\Om_T}\sum_{i\in\mathcal I_t}
                  \max_{r\in\Recv_T\setminus E}k_{ir}\right\}.
 \label{eq:cut}
\end{equation}
For each omitted box in Fig.~\ref{fig:reuse}(a), we use the two-element cut construction of \source{https://proceedings.neurips.cc/paper_files/paper/2011/hash/d81f9c1be2e08964bf9f24b15f0e4900-Abstract.html}{Jegelka et al. (2011, Fig.~2)}. For a fixed transmission history, all omissions drawing on detection $r$ share one source edge of capacity $\lambda w_r$. A match from $r$ to a box $i$ in an omitted report has capacity $k_{ir}$. The edge from $i$ to the sink has capacity $m_i=\max_{r\in\Recv_T} k_{ir}$.

Place the historical detections in $E$ on the sink side of a cut and the rest on the source side. The cut costs $\lambda\sum_{r\in E}w_r$ at the source. Placing each $i$ on its cheaper side adds $\min\{m_i,\sum_{r\notin E}k_{ir}\}$. With at most two matches, this is the largest surviving overlap, or zero if neither survives. Minimizing over $E$ therefore gives~\eqref{eq:cut}. By the \source{https://doi.org/10.1515/9781400875184}{max-flow min-cut theorem}, this coverage is the maximum flow.

For box $i$, let $a_i,b_i$ denote the overlaps with the older and newer matches, and $u_i,v_i$ their remaining allowances. Missing matches contribute zero. We draw first on the older match because it expires now. The two contributions and the cost of skipping the report are
\begin{align}
 f_i&=\min\{a_i,u_i\},\nonumber\\
 g_i&=\min\{b_i,v_i,\max(a_i,b_i)-f_i\},\nonumber\\
 L_t&=W_t-\sum_{i\in\mathcal I_t}(f_i+g_i).
 \label{eq:debit}
\end{align}
On omission, the UAV deducts $f_i$ and $g_i$ from the two allowances. A transmission leaves both balances intact and assigns $\lambda w_i$ to each newly reported detection. This allowance caps the cumulative credit assigned to a detection. Losing that detection can remove more geometric coverage than the allowance, since the net omission cost already includes the uncredited part.\looseness=-1\relax

\source{https://doi.org/10.1137/1.9781611972238.ch3}{Glover's matching rule} for convex bipartite graphs also gives priority to the earliest expiry. Here, credit is divisible and each edge has a capacity. To prove optimality, process the omissions of any maximum flow in time order. Increasing the older contribution to $f_i$ fills spare capacity at $i$ or displaces an equal amount from the newer match. The older match has no future use. Raising the newer contribution to $g_i$ can displace at most the same amount at its one remaining opportunity. One-to-one matching makes these exchanges independent across current boxes. Repeating them preserves the optimum and gives $D_T=\sum_{t\in\Om_T}L_t$ for every prefix of the fixed history. The UAV can thus evaluate the cost without solving a flow problem on board.\looseness=-1\relax

Once delivery records are available, let $\gamma_r\leq\lambda w_r$ denote the cumulative credit drawn from detection $r$ through $T$. For each omitted box, credits from available matches sum to at most their largest overlap. The cumulative uncovered weight is therefore at most $D_T+\sum_{r\in E}\gamma_r$. Since the sum of all credits equals the total omitted weight minus $D_T$, this bound cannot exceed the omitted weight. Evaluating it for the realized set $E$ requires a retrospective check.

\subsection{Reserving credit for later reports}
\label{sec:reserve}
Saving credit for a longer report may save more bytes. Let $B_t$ be the balance after adding $r_t=(1-\rho)W_t$, with $B_1=r_1$. The UAV must transmit if $L_t>B_t$. Otherwise, we estimate the value of keeping credit from past costs and lengths $(L_s,c_s)$, including those of transmitted reports
\begin{equation}
 V_{t-1}(b)=
 \max_{\substack{0\leq y_s\leq1,\ s<t\\
 \sum_{s<t} L_s y_s\leq b+\sum_{s<t}r_s}}
 \sum_{s<t}c_s y_s .
 \label{eq:value}
\end{equation}
The fractions $y_s$ enter only this estimate. When $L_t\leq B_t$, the UAV omits the report if and only if the immediate saving covers the estimated loss of future savings,
\begin{equation}
 c_t\ \geq\ V_{t-1}(B_t)-V_{t-1}(B_t-L_t).
 \label{eq:schedule}
\end{equation}
After the decision, the UAV records $(L_t,c_t)$ and updates $B_{t+1}=B_t-(1-x_t)L_t+r_{t+1}$. A nonnegative balance enforces~\eqref{eq:budget}, as it does for a greedy scheduler that omits whenever credit suffices. The estimate in~\eqref{eq:value} ignores how the current decision changes future matches. Exact cost evaluation for a given history thus leaves the choice of transmission times heuristic.

We solve the fractional knapsack in~\eqref{eq:value} by descending $c_s/L_s$. Zero-cost opportunities cancel in the difference. An augmented balanced tree stores subtree costs and bytes, giving $O(\log t)$ query and insertion time and $O(t)$ space. We use tolerances of $10^{-12}$ for credit and $10^{-9}$ bytes for the comparison in~\eqref{eq:schedule}. Matching requires $O(K^2)$ footprint comparisons for at most $K=8$ boxes per frame.

\subsection{Offline Lower Bound on Traffic}
\label{sec:offline}
To benchmark the online heuristic, we optimize over the full sequence. Let $\mathcal{F}_T$ contain binary schedules satisfying~\eqref{eq:budget} at every prefix and never sending empty reports. The minimum traffic is
\begin{equation}
 C_T^\star=\min_{x_{1:T}\in\mathcal{F}_T}\sum_{t=1}^T c_t x_t .
 \label{eq:minimum}
\end{equation}
Only the last three actions affect the next omission cost. A detection sent at $t-2$ may have supplied credit at $t-1$ in competition with a detection from $t-3$. Since the UAV transmitted at $t-2$, it drew no credit then, so the older detection still had its full allowance at $t-1$. For each three-action suffix, dynamic programming retains nondominated pairs of cumulative bytes and cost. It tries both actions, discards infeasible prefixes and merges ties. We use a prefix tolerance of $10^{-12}$. The bound concerns traffic alone.

\section{Experimental Setup}
\label{sec:protocol}

We measure attempted bytes and vehicle detection accuracy with fixed detectors and receiver. All experiments use the original format in~\eqref{eq:bytes} except the two-format comparison in Table~\ref{tab:geometry}.

\subsection{Datasets and Metrics}

Cooperative perception datasets vary in sensing modalities and tasks~\cite{dataset}. We evaluate car detection on synchronized UAV and vehicle LiDAR scans in both datasets (Table~\ref{tab:splits}). All front ends share inputs. A stream is one front end's output on one real clip or one simulated transmitter--receiver pair.

\begin{table}[t]
\centering
\caption{Data used for fitting and evaluation}
\label{tab:splits}
\footnotesize
\setlength{\tabcolsep}{3.7pt}
\begin{tabular*}{\columnwidth}{@{\extracolsep{\fill}}lrrr@{}}
\toprule
Subset & Clips or pairs & Groups & Scan pairs\\
\midrule
V2U4Real source fitting & 8 & 8 & 3,131\\
V2U4Real validation & 9 & 8 & 2,474\\
\midrule
OPV2V-Air transfer & 45 & 16 & 5,808\\
OPV2V-Air supplemental & 4 & 2 & 198\\
\bottomrule
\end{tabular*}
\fignote{Groups are parent recordings or simulated scenes. The source and validation clips come from the same eight recordings.}
\end{table}

For source fitting, we use 8 of the 25 \source{https://openaccess.thecvf.com/content/CVPR2026/papers/Li_V2U4Real_A_Real-world_Large-scale_Dataset_for_Vehicle-to-UAV_Cooperative_Perception_CVPR_2026_paper.pdf}{V2U4Real} training clips (Li et al., 2026), taking the lowest-indexed training clip from each recording. The nine validation clips span the same eight recordings at disjoint times. We retain all 2,474 pairs, including 62 repeated ground scans paired with distinct UAV scans. For each validation clip, we exclude its recording from the downstream fitting lists and calibration samples. However, the source features and predictions are shared across folds. The models that produced them may have used that recording's training clip.

We transfer the models and sender parameters fitted on all eight source clips to the LiDAR data released with OPV2V-Air. This extension of \source{https://doi.org/10.1109/ICRA46639.2022.9812038}{OPV2V} (Xu et al., 2022) accompanies \source{https://arxiv.org/abs/2603.13919v2}{AGuide} (Wu et al., 2026, v2). We merge annotations by object identifier in the vehicle frame. The test split contains 5,808 observations from 45 pairs at 2,107 distinct scene--time combinations in 16 scenes. We analyze 198 additional pairs of scans from two validation scenes separately.

We count attempted application-layer bytes, excluding sensor inputs and radio headers. For $N$ paired observations, mean traffic is $\sum_{m=1}^3 C_N^{(m)}/(3N)$, including silent instants and lost packets. We sum bytes across the three front ends and divide the reduction by the total bytes of the stated reference. Unless specified, the reference is \emph{Full}, which sends every eligible nonempty report in the same format.

We retain ground-truth boxes with all corners in $[-15,100]\times[-80,80]\times[-4,4]$~m in the vehicle frame and exclude those centered in the host region $[-1.95,2.95]\times[-1.1,1.1]$~m in BEV. We score oriented BEV boxes. The shared report receiver filters implausible geometry and applies rotated nonmaximum suppression at IoU 0.15. The benchmark matcher assigns predictions in decreasing confidence to unmatched ground truth separately at IoU 0.50 and 0.70. We pool all scored detections within each split and front end, sort by confidence and integrate the precision envelope over recall. We report the resulting \APf{} and \APs{} as percentages, their changes in percentage points, and their arithmetic means over the three front ends. Counts of true and false positives (TP and FP) sum the three runs and can include the same physical vehicle multiple times.

\subsection{Detection and Fusion}

For each detector we use the epoch-40 checkpoint from V2U4Real. We evaluate \source{https://proceedings.neurips.cc/paper_files/paper/2022/hash/1f5c5cd01b864d53cc5fa0a3472e152e-Abstract-Conference.html}{Where2comm}, the \source{https://doi.org/10.1609/aaai.v39i9.33078}{DSRC student}, and \source{https://doi.org/10.1109/ICRA48891.2023.10160546}{CoAlign}. All three use \source{https://doi.org/10.1109/CVPR.2019.01298}{PointPillars}, with $0.4\times0.4\times8$~m pillars, at most 32 points per pillar and up to 70,000 pillars at inference. We freeze each single-agent branch and generate proposals independently at the UAV and vehicle. DSRC uses only the student detection path.

To control for alignment and association effects~\cite{costfe,twin}, all policies share point-cloud preparation, detector outputs and ground processing. In the order above, the UAV keeps scores strictly above $0.20$, $0.25$, and $0.20$. The fields in~\eqref{eq:bytes} undergo no further quantization or compression.

The UAV aligns each scan to gravity and shifts the 20th height percentile within 32~m to $-2.4$~m, using all points if fewer than 100 lie within that radius. It remaps intensities by quantile when the central 90\% intensity intervals of the scan and source profile are disjoint. If the point count within 40~m falls below the source first quartile minus 1.5 interquartile ranges, it adds up to two earlier scans within 205~ms, compensating for platform motion only. Before detection, it corrects local ground height on a 4~m grid and shifts points down by 0.6~m. It reverses both adjustments at each predicted center. The support term in~\eqref{eq:weight} uses only the current scan. The simulated vehicle also uses source intensity calibration.

The host classifier in~\eqref{eq:host} uses vehicle poses only to generate training labels. We label boxes centered within 3~m longitudinally and 1.5~m laterally of the vehicle origin as the host, which can include a nearby vehicle. We fit a histogram gradient boosting classifier on 103 airborne features for 105 iterations with a learning rate of 0.075, at most nine leaves per tree and at least 62 samples per leaf. Every scheduler uses the same classifier without access to vehicle pose at inference.

The receiver transforms incoming boxes using the reported UAV pose and its current pose. It pools proposals from the current and two preceding opportunities within 205~ms. A learned fusion stage scores them from the vehicle scan and temporal agreement over up to ten observations within 1.001~s, including the current one. The receiver checks direct detections and constant-velocity predictions against the current scan. Each track retains up to five direct updates and expires after 1.205~s without one. Extrapolation cannot renew a track. This local history is independent of the sender's two-opportunity limit.

\begin{table*}[t]
\centering
\caption{Detection accuracy and attempted application traffic under lossless delivery}
\label{tab:main}
\footnotesize
\setlength{\tabcolsep}{2.8pt}
\renewcommand{\arraystretch}{1.12}
\begin{tabular*}{\textwidth}{@{\extracolsep{\fill}}llrrrrrrrr@{}}
\toprule
 & &\multicolumn{2}{c}{Feature fusion, \APpair}&\multicolumn{3}{c}{Common report receiver, \APpair}&\multicolumn{2}{c}{Bytes/frame}&Saving\\
\cmidrule(lr){3-4}\cmidrule(lr){5-7}\cmidrule(lr){8-9}
Subset & Front end & Native & \shortstack{Native +\\postprocessing} & Local & Full & Proposed & Full & Proposed & vs.\ Full (\%)\\
\midrule
\datamainrows
\bottomrule
\end{tabular*}
\fignote{Each pair gives \APf{} and \APs{} in percent. Aggregate AP averages the three front ends. Traffic pools all model frames. Differences and ratios use unrounded values. Native + postprocessing applies the same final point-cloud refinement, confidence update, and track extrapolation to the native feature-fusion outputs. Both feature-fusion columns compare system accuracy only. Local receives no UAV reports. Full sends every eligible report using the same format and receiver as Proposed and is the reference for savings.}
\end{table*}

\subsection{Reporting Policies}

\emph{Local} receives no UAV reports but uses the same receiver as \emph{Full} and the proposed policy. We also evaluate native feature fusion with and without the final vehicle-side postprocessing. Both bypass report association and use the same simulation sensor corrections. Neither enters the traffic comparison because feature coding affects payload size~\cite{cpsc,prag}.

Every stream starts with empty history and zero credit. Unless specified, $\rho=0.90$ and $\lambda=0.50$. Each ablation removes one scheduling rule or changes the observation weights. We rerun each policy from the first frame. \emph{Equal} splits each allowance evenly between the two opportunities and discards unused credit from the first. It retains the same budget reservation rule.\looseness=-1\relax

\emph{Whole-report accounting} restricts $E$ in~\eqref{eq:worst} to unions of complete reports. It retains the proposed weights, matching, reservation and parameters. Both policies send complete reports.

\emph{Paced by size} estimates the proposed policy's transmission fraction $\pi$ for each packet length on the source clips. It transmits when the target $\lfloor j\pi+1/2\rfloor$ increases at occurrence $j$. Unseen lengths use the overall source byte ratio to Full. \emph{Bounded pacing} forces transmission if omission would violate~\eqref{eq:budget} and counts forced transmissions toward subsequent targets.

For \emph{calibrated Equal}, we chose the internal budget parameter on source clips to bring total bytes as close as possible to those of the proposed policy. The selected values were 0.860 or 0.865 across folds. A separate check uses the original weights, $\rho=0.90$, and $\lambda=0.50$ at each prefix. It forces transmission whenever omission would violate~\eqref{eq:budget}. Both balances follow the actual transmission history. Both pacing controls and calibrated Equal are post hoc comparisons. The validation results for pacing by size motivated the bounded variant.

\subsection{One-Way Link Replay}

The main experiments assume timely delivery. Open-road V2I tests illustrate the effects of link variation~\cite{hightest}. For our air-to-ground replay, we simulate original-format reports along validation trajectories at 5.9~GHz, as in vehicle--UAV measurements~\cite{meas}. We assume 23~dBm transmit power, half-wave dipoles and free-space loss over the slant range. We also model orientation-dependent polarization mismatch, a phenomenon studied in UAV mmWave links~\cite{polarfix}. For elevation $\theta$ in degrees, the model of Al-Hourani \emph{et al.}~\cite{alhourani14} with urban parameters from~\cite[Table~I]{roadlos} gives the line-of-sight (LoS) probability
\begin{equation}
 P_{\mathrm{LoS}}(\theta)=
 [1+9.61\exp\{-0.16(\theta-9.61)\}]^{-1}.
 \label{eq:los}
\end{equation}
We map a Gaussian process with lag-one correlation 0.75 at 100~ms intervals to the two propagation states by quantile. Excess losses are 1~dB in line of sight and 20~dB under obstruction. For replay, we set receiver sensitivity and noise power to $-92$ and $-98$~dBm, respectively.

At 6~Mb/s on a 10~MHz channel, each 8~$\mu$s OFDM symbol carries 48 data bits (\source{https://www.etsi.org/deliver/etsi_en/302600_302699/302663/01.03.01_60/en_302663v010301p.pdf}{ETSI EN 302 663 V1.3.1}). We assume 66 bytes of protocol overhead per nonempty report, excluded from application traffic. For $c$ application bytes, the airtime in microseconds is
\begin{equation}
 \tau(c)=40+8\left\lceil\frac{22+8(c+66)}{48}\right\rceil .
 \label{eq:airtime}
\end{equation}
In each 100~ms window, 40 contenders each release one 300-byte packet at independent uniform times. The UAV releases its report at 25~ms. Each node waits 110~$\mu$s after release or the end of a busy period, whichever is later. When first blocked, it draws a backoff of 0 to 15 slots of 13~$\mu$s each. Further busy periods freeze the remaining count. Simultaneous starts collide. We omit hidden nodes and retransmissions.

We subtract 0, 5, 10, or 15~dB from the signal-to-noise ratio before looking up the decoding probability for each length. We compute the curves from the \texttt{NistErrorRate} model in \source{https://github.com/sommer/veins/releases/tag/veins-5.3.1}{Veins 5.3.1} for quadrature phase-shift keying with rate-$1/2$ coding. The policies in this replay share the same random draws for access, propagation and decoding. We rerun the receiver using only reports delivered within 50~ms of release, compute AP for each trace, and average over 32 traces per condition.

\section{Results and Analysis}
\label{sec:results}

\subsection{Traffic Savings and Detection Accuracy}

All three front ends send fewer bytes than Full (Table~\ref{tab:main}). On V2U4Real, sending 2,412 of 4,147 reports reduces traffic from 650,338 to 400,168 bytes (38.47\%). On OPV2V-Air, sending 7,009 of 10,908 cuts traffic from 1,789,064 to 1,209,014 bytes (32.42\%). Pooled over front ends, savings span 30.20\% to 52.52\% across all eight recordings and 27.87\% to 37.35\% across all 16 simulated scenes.

With field precision unchanged, omitting 1,735 headers and 3,155 detections saves 250,170 bytes on validation. Omitting 3,899 headers and 7,648 detections saves 580,050 bytes on transfer. At 86 bytes per header and 32 per detection, headers account for 59.64\% and 57.81\% of these savings.

\begin{figure*}[!t]
\centering
\includegraphics[width=\textwidth]{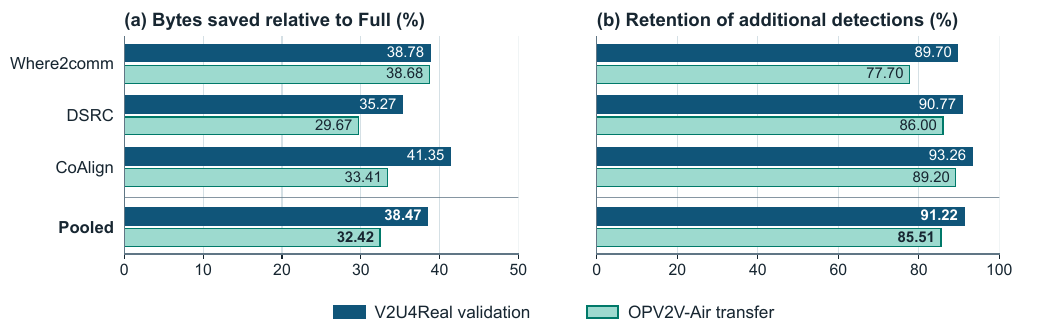}
\caption{Traffic reduction and detection retention under timely delivery. (a) Fraction of application bytes saved relative to Full. (b) Fraction of targets missed by Local and detected by Full that Proposed still detects at IoU 0.50. Pooled ratios use the sums of bytes or target counts over the three front ends.}
\label{fig:retained}
\end{figure*}

Relative to Full, mean \APpair{} decreases by 1.68/1.36 points on validation and 0.19/0.05 on transfer. Reports carry 75.41\% and 78.08\% of total observation weight, above the 60\% minimum in~\eqref{eq:mass}. Leaving out one group at a time yields savings of 37.44\% to 40.08\% and 32.12\% to 32.73\%, respectively.

Among targets missed by Local but detected by Full at IoU 0.50 (Fig.~\ref{fig:retained}), the scheduler retains 2,547 of 2,792 detections on validation (91.22\%) and 2,378 of 2,781 on transfer (85.51\%), counting each frame and front end separately. For Where2comm, savings differ by only 0.10 percentage points between datasets, yet retention differs by 12.00 points.

The smaller AP loss on transfer coincides with a smaller gain from aerial observations. Full improves \APpair{} over Local by 1.42/0.69 points on transfer, compared with 18.45/14.87 on validation.

At the default score threshold and IoU 0.50 on validation, scheduling yields 199 fewer true positives and 620 fewer false positives than Full. Compared with native feature fusion, it yields 2,545 more true positives and 4,382 more false positives. The latter comparison also changes the representation and receiver.

\subsection{Ablation Study}
\label{sec:reuseexp}

We remove one scheduling rule at a time and rerun each policy from the first frame in both formats (Table~\ref{tab:geometry}). A nonempty report with $n_t$ detections occupies $86+32n_t$ bytes in the original format. With Concise Binary Object Representation (CBOR, \source{https://www.rfc-editor.org/rfc/rfc8949.html}{RFC 8949}), each of the eight fields per detection carries a descriptive key, giving $66+114n_t$ bytes per nonempty report. Both formats decode to identical values in the same order. These ablations assume on-time delivery. The observation weight ablations in Table~\ref{tab:variants} use the original format.

\begin{table*}[!t]
\centering
\caption{Scheduling ablations under two report formats}
\label{tab:geometry}
\small
\setlength{\tabcolsep}{3.5pt}
\renewcommand{\arraystretch}{1.08}
\begin{tabular*}{\textwidth}{@{\extracolsep{\fill}}llrrrrrr@{}}
\toprule
 & & \multicolumn{3}{c}{Original} & \multicolumn{3}{c}{CBOR with descriptive keys}\\
\cmidrule(lr){3-5}\cmidrule(lr){6-8}
Dataset & Policy & B/frame & Saved & \APpair & B/frame & Saved & \APpair\\
\midrule
\datageometry
\bottomrule
\end{tabular*}
\fignote{Savings are relative to full reporting in the same format. Bytes per frame include silent frames. AP is averaged over the three front ends. Differences use unrounded values. The gains are not additive.}
\end{table*}

\emph{Historical reuse.} Reuse yields the largest increase in savings in both formats. With reuse disabled, the sender retains budget reservation but charges the full observation weight for each omission. In the original format, reuse cuts transmissions by a net 542 reports on validation and 1,169 on transfer, raising savings by 13.87 and 11.39 percentage points, respectively. With descriptive keys, the gains are 14.52 and 12.08 points. On validation, reuse reduces \APpair{} by 1.11/0.95 points in the original format and by 1.01/0.73 points with descriptive keys. On transfer, \APf{} falls by 0.08 points and \APs{} by less than 0.01 points in both formats.

\begin{figure*}[!t]
\centering
\includegraphics[width=\textwidth]{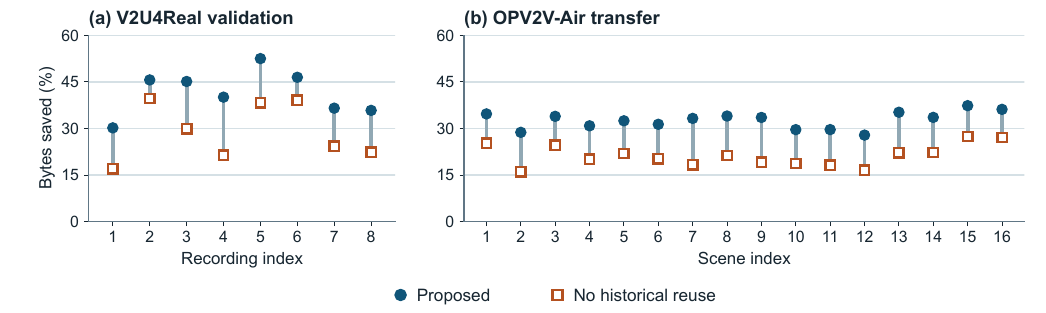}
\caption{Historical reuse within each recording or scene using the original format. Each line connects two runs on the same inputs with budget reservation enabled. Both savings rates use the bytes sent by Full within that group, pooled over clips or pairs and all three front ends. Groups follow identifier order.}
\label{fig:groupreuse}
\end{figure*}

With the original format, reuse increases savings in all 24 groups (Fig.~\ref{fig:groupreuse}). The gains range from 5.99 to 18.67 percentage points across eight recordings and from 9.10 to 14.94 points across 16 simulated scenes.

\emph{Second use.} Both runs retain two matching opportunities. The control discards the remaining allowance after the first draw. Thus the second opportunity refers to time, whereas a second use requires positive credit from the same detection at both opportunities. If the UAV transmits at the first opportunity, the allowance remains untouched. Allowing a second draw raises savings by 0.90 and 0.39 points in the original format and by 0.86 and 0.42 points with descriptive keys. In the original format, the second opportunity accounts for 49.80\% and 47.77\% of all credit, but second uses account for only 2.88\% and 2.62\%. We used the original-format sender logs to identify detections first credited at the second opportunity. Of their credited weight, 90.70\% on validation and 86.60\% on transfer came from detections already matched with positive overlap weight at the first opportunity, when the UAV transmitted.

\emph{Reservation.} Without reservation the sender omits whenever credit suffices and carries the remainder forward. Restoring reservation raises savings by 2.23 and 0.71 points in the original format and by 2.63 and 1.11 points with descriptive keys. In the original format, the changes in \APpair{} are $-0.015/-0.063$ points on validation and $+0.004/-0.011$ points on transfer. Valuing each omission in bytes instead of one unit increases savings by only 1.53 and 0.57 points in the original format and by 2.99 and 1.55 points with descriptive keys.

\begin{table}[!t]
\centering
\caption{Ablation of aerial observation weights in the original format}
\label{tab:variants}
\footnotesize
\setlength{\tabcolsep}{0.9pt}
\renewcommand{\arraystretch}{1.10}
\begin{tabular*}{\columnwidth}{@{\extracolsep{\fill}}lrrrrrr@{}}
\toprule
 & \multicolumn{3}{c}{Validation} & \multicolumn{3}{c}{Transfer}\\
\cmidrule(lr){2-4}\cmidrule(lr){5-7}
Variant & B/frame & \APf & \APs & B/frame & \APf & \APs\\
\midrule
\datavariants
\bottomrule
\end{tabular*}
\fignote{The first three rows each remove one factor. Score only removes all three and uses $[s_i(1-p_i)]^2$. Each run recomputes the weighted overlaps, available credit, and decisions with $\rho=0.90$ and $\lambda=0.50$.}
\end{table}

\emph{Observation weights.} Removing scan support adds 4.88 and 2.04~B/frame on validation and transfer. Removing solid angle has opposite effects across datasets. Dropping range saves 0.30~B/frame and improves both AP scores on validation, but slightly lowers \APf{} on transfer. To isolate the change in the constraint, we kept the no-range decisions fixed and rescored them with the original weights. The omission cost then exceeded~\eqref{eq:budget} in 24 of 27 validation streams and 124 of 135 transfer streams, compared with none for the full scheduler. The range term shows no consistent AP gain.

\subsection{Traffic and Accuracy Across Operating Points}

\begin{figure*}[t]
 \centering
 \includegraphics[width=\textwidth]{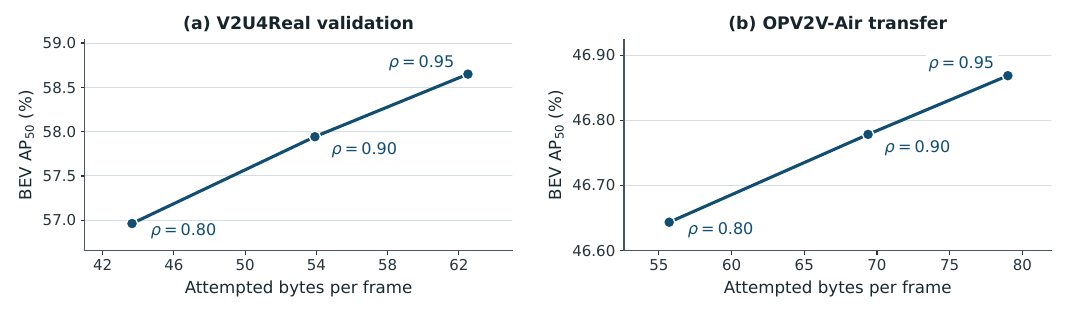}
 \caption{Traffic and detection accuracy of the proposed scheduler as $\rho$ varies at $\lambda=0.50$. Markers denote evaluated settings. The two panels use different vertical scales.}
 \label{fig:curve}
\end{figure*}

Tightening the omission limit trades savings for accuracy (Fig.~\ref{fig:curve}). As $\rho$ rises from 0.80 to 0.95, savings fall from 50.19\% to 28.66\% on validation and from 45.74\% to 23.06\% on transfer. Mean \APf{} rises from 56.96 to 58.65 and from 46.64 to 46.87, respectively.

Raising $\lambda$ increases both the allowance per detection and the penalty for its loss. At $\rho=0.90$, raising $\lambda$ from 0.25 to 1 increases savings from 31.83\% to 42.99\% on validation and from 27.55\% to 36.07\% on transfer. The corresponding \APf{} values fall from 58.76 to 57.54 and from 46.80 to 46.75.

\begin{table*}[!t]
\centering
\caption{Traffic, detection accuracy, and prefix budget violations in the original format}
\label{tab:policies}
\small
\setlength{\tabcolsep}{3.5pt}
\renewcommand{\arraystretch}{1.08}
\begin{tabular*}{\textwidth}{@{\extracolsep{\fill}}lrrrrrr@{}}
\toprule
 & \multicolumn{3}{c}{V2U4Real} & \multicolumn{3}{c}{OPV2V-Air}\\
\cmidrule(lr){2-4}\cmidrule(lr){5-7}
Policy & B/frame & \APpair & Violation rate & B/frame & \APpair & Violation rate\\
\midrule
\datapolicies
\bottomrule
\end{tabular*}
\fignote{We check~\eqref{eq:worst} and~\eqref{eq:budget} at each instant using each policy's transmission history with $\rho=0.90$ and $\lambda=0.50$. The violation rate is the percentage of prefixes for which $D_T$ exceeds the shared budget in~\eqref{eq:budget} under per-detection accounting. Prefixes within a stream share observations. Bytes per frame include silent frames. AP is averaged over three front ends under timely delivery. Differences use unrounded values.}
\end{table*}

Whole-report accounting satisfies its own limit at every prefix. Under the per-detection test, it exceeds the limit at 3,478 of 7,422 prefixes on validation and 9,310 of 17,424 on transfer (Table~\ref{tab:policies}). The proposed policy satisfies the limit throughout, at an additional cost of 1.54 and 2.35 bytes per frame, respectively, relative to whole-report accounting.

Under the same prefix budget with per-detection accounting, the proposed policy uses 7.65\% and 4.50\% fewer bytes than bounded pacing on validation and transfer, respectively. Relative to calibrated Equal, the reductions are 3.37\% and 0.86\%. Across both comparisons, mean AP at the two thresholds is 0.228 to 0.271 points lower on validation and differs by at most 0.026 points on transfer. Unconstrained pacing by size uses 0.07 and 4.18 fewer bytes per frame, respectively, and achieves slightly higher AP at both thresholds on validation, but exceeds the limit at 89.76\% and 94.56\% of prefixes.

For two offline controls, we matched the proposed transmission count within each stream and packet size. One spaces transmissions evenly. The other retimes the no-reuse schedule, prioritizing its original transmissions, then larger omission costs, then earlier instants. Both controls can violate the prefix limit. Proposed exceeds retimed no-reuse on both mean AP scores and stays within 0.20 points of even spacing, scoring lower on validation and higher on transfer.

Solving~\eqref{eq:minimum} offline gives minima of 364,416 and 1,118,868 bytes at the default settings. The corresponding maximum savings of 43.97\% and 37.46\% exceed the online savings of 38.47\% and 32.42\% by 5.50 and 5.04 points.

\subsection{Object Association and Detection Gains}

\label{sec:impact}

Reuse is most readily interpretable when overlapping boxes refer to the same vehicle. To examine this association, we use annotations only after scheduling and inspect all matches that contribute positive coverage at omitted instants. At each endpoint, we assign the airborne detection to the annotation with the highest IoU satisfying the threshold. In the archived inputs, no two eligible detections matched the same annotation at a given threshold. We sum $f_i$ and $g_i$ over links with identical annotation identifiers and divide by all assigned credit, retaining links with unmatched endpoints in the denominator.

\begin{table}[t]
\centering
\caption{Annotation support for historical reuse}
\label{tab:ids}
\footnotesize
\setlength{\tabcolsep}{2.0pt}
\renewcommand{\arraystretch}{1.12}
\begin{tabular*}{\columnwidth}{@{\extracolsep{\fill}}lrrrrr@{}}
\toprule
Panel & IoU & Links & Both (\%) & Same (\%) & Projected (\%)\\
\midrule
\datapairrows
\bottomrule
\end{tabular*}
\fignote{The link count includes all positive allocations. Both is the share of all credit for which both endpoints have an annotation match. Same additionally requires equal identifiers. Projected tests the pose-aligned old box against the current row's assigned annotation, regardless of the old match. The three percentages use all allocated credit as the denominator.}
\end{table}

At IoU 0.50, equal identifiers account for 70.38\% of assigned credit on validation and 50.92\% on transfer (Table~\ref{tab:ids}). Conditional on both endpoints having a match, the shares reach 98.84\% and 100\%. The difference between these two measures reflects the substantial credit assigned to links with at least one unmatched endpoint. We also checked the effect of abrupt jumps in the annotated tracks. Excluding equal-ID credit when endpoint displacement divided by elapsed time exceeds 35~m/s leaves the two unconditional percentages unchanged to two decimals.

Even for a consistent identity, the historical box may no longer localize the target. We therefore project it using platform poses alone, without compensating for target motion. Only 22.51\% of transfer credit satisfies this test at IoU 0.50, compared with 64.00\% on validation. Annotation agreement measures neither the value of a packet after fusion nor the precision of a track extrapolation.

Under lossless delivery we toggle one report at a time, holding all other decisions fixed. We replay the receiver at 15,444 nonempty opportunities (4,147 validation, 10,908 transfer and 389 supplemental). For both selected and omitted reports, we subtract counts without that report from counts with it.

\begin{table}[t]
\centering
\caption{Immediate change in detections per 100 reports}
\label{tab:impact}
\footnotesize
\setlength{\tabcolsep}{1pt}
\renewcommand{\arraystretch}{1.10}
\begin{tabular*}{\columnwidth}{@{\extracolsep{\fill}}lllrrrr@{}}
\toprule
 & & &\multicolumn{2}{c}{All reports}&\multicolumn{2}{c}{Matched strata}\\
\cmidrule(lr){4-5}\cmidrule(lr){6-7}
Subset & IoU & Decision & TP & FP & TP & FP\\
\midrule
\dataimpactrows
\bottomrule
\end{tabular*}
\fignote{Decision is the actual action in the original replay. For each clip or pair, front end and packet length, we average changes for sent and omitted reports separately. The two matched means use the same stratum weights, each equal to the smaller of the sent and omitted counts. A positive FP change denotes extra false alarms.}
\end{table}

Table~\ref{tab:impact} compares the immediate detection gains from sending selected reports and restoring omitted reports. At IoU 0.50 on validation, the two groups add 11.28 and 4.03 true positives per 100 reports. After matching by clip, front end, and packet length, the gains are 7.63 and 4.65 across 111 strata with a total weight of 1,467. On transfer, the matched gains are 4.32 and 2.26 across 533 strata with a total weight of 3,543. Both groups also add false positives. At IoU 0.70 on validation, the matched increase in false positives is larger for selected reports.

\begin{figure*}[!t]
 \centering
 \includegraphics[width=\textwidth]{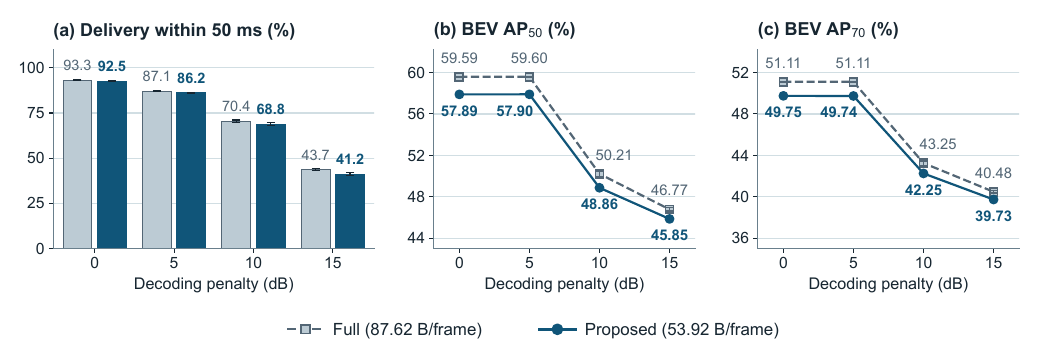}
 \caption{One-way link replay on V2U4Real using the original format. (a) Percentage of attempted reports delivered within 50~ms. (b), (c) BEV detection AP at IoU 0.50 and 0.70. Values are means over 32 shared traces per penalty. Error bars show one sample standard deviation and may be smaller than the markers. At 0~dB, propagation losses and contention still apply.}
 \label{fig:radio}
\end{figure*}

We also counted detections in the current and up to two subsequent frames. At IoU 0.50, matched gains per 100 selected and reinstated reports were 14.05 and 8.06 true positives on validation and 9.05 and 4.22 on transfer. Overlapping windows prevent extrapolation to a change of policy.

We then removed one transmitted report at a time, holding the schedule fixed and delivering all other reports on time. In 221 of 2,412 validation cases and 487 of 7,009 transfer cases, both subsequent instants had an eligible nonempty report that the UAV omitted. Removal reduced the true-positive count at IoU 0.50 at one or both subsequent instants in 16 and 18 cases, respectively, and at both instants in 4 and 9 cases. Frame-level counts cannot establish whether the same vehicle was affected twice.

Within each stratum we ranked report pairs with unequal immediate gains in true positives. A correct order scores one, a tie one half, and a reversal zero. At IoU 0.50, $L_t$ and $W_t$ score 0.555 and 0.542 over 11,493 validation pairs and 0.572 and 0.570 over 10,136 transfer pairs. At IoU 0.70 the validation score for $L_t$ falls to 0.500. The debit thus has limited ability to rank individual reports by detection benefit.

\subsection{Transfer Across Datasets and Viewpoints}

\begin{table}[t]
\centering
\caption{Sensitivity to aerial inputs on OPV2V-Air}
\label{tab:sensor}
\footnotesize
\setlength{\tabcolsep}{1.2pt}
\renewcommand{\arraystretch}{1.12}
\begin{tabular*}{\columnwidth}{@{\extracolsep{\fill}}lrrrrr@{}}
\toprule
 &\multicolumn{2}{c}{B/frame}&Saved&\multicolumn{2}{c}{\APf}\\
\cmidrule(lr){2-3}\cmidrule(lr){5-6}
Aerial input & Full & Prop. & (\%) & Full & Prop.\\
\midrule
\datasensorrows
\bottomrule
\end{tabular*}
\fignote{All rows use gravity alignment, a shared height reference and the same vehicle intensity correction. Starting from one scan, successive rows add intensity remapping, local height correction and up to two past scans. Savings use Full in the same row. Local scores 45.55 \APf{} throughout.}
\end{table}

The 32.42\% saving on transfer in Table~\ref{tab:main} is relative to Full with the same scan history. Absolute traffic also depends on how the UAV processes its point clouds. On validation, 2,472 of 2,474 inputs use one scan and two use a pair. On transfer, 5,637 of 5,808 inputs use three scans. Table~\ref{tab:sensor} reports both relative savings and absolute traffic. On transfer, using the adaptive scan history raises the proposed sender's \APf{} from 45.78 with a single height-corrected scan to 46.78. The same change raises traffic from 22.01 to 69.39~B/frame. With raw intensity on both sides, Local, Full and Proposed attain only 24.12, 24.80 and 24.69 \APf. Much of the absolute transfer performance therefore depends on the sensor pipeline.

The ground viewpoint can also change the value of the same aerial observations. To examine this effect, we send each simulated UAV's unchanged stream to every other vehicle in its scene. This gives 92 additional directed pairs and 11,830 receiver observations per front end in the same 16 scenes. We count the sender's bytes once per broadcast. With the receiving vehicle's original pair annotations, Local, Full and Proposed obtain 46.00/33.54, 49.19/34.82 and 48.63/34.67, respectively. Using the scene's union of annotations gives 45.22/32.96, 48.35/34.22 and 47.81/34.08. The shared packet stream is identical at every receiver. The extra pairs do not increase the number of independent scenes.

Proposed and Full share a score threshold per front end, fitted on source Full streams for 0.20 false positives per frame. For validation, the threshold calculation omits scores from the corresponding source recording. For transfer, we fit on all eight source clips without target-domain recalibration. On validation, Proposed and Full yield 0.152 and 0.169 false positives per frame at recalls of 52.65\% and 55.27\%. On transfer, both exceed the target, reaching 0.830 and 0.836 false positives per frame, respectively.

\subsection{Link Replay and Sender Overhead}

Link replay and sender timing use the original format. The open-loop UAV makes the same decisions under all four simulated link conditions. On validation it attempts 53.92~B/frame, compared with 87.62 for Full. Including protocol overhead and symbol rounding in~\eqref{eq:airtime}, mean simulated transmit airtime per UAV falls from 193.42 to 116.33~$\mu$s per frame (39.85\%). With one opportunity per 100~ms, this saves about 0.077 percentage points of the window. The calculation excludes access delays and processing time. Assessing network congestion would require measurements with multiple transmitters.

Figure~\ref{fig:radio} shows that from 0 to 5~dB, on-time delivery falls from 92.49\% to 86.21\% for the proposed scheduler, yet both AP scores change by less than 0.02 points. At 10~dB, \APf{} drops to 48.86. At 15~dB only 41.20\% of reports arrive on time and \APpair{} reaches 45.85/39.73, compared with 46.77/40.48 for Full. Under all five conditions, both mean AP scores for Proposed trail those of both pacing policies by up to 0.398 points.\looseness=-1\relax

The bound treats every detection in an on-time report as available until expiry, ignoring receiver filtering. All shares use total observation weight. At 15~dB, the original bound averaged 34.95\%, exceeding the omitted share of 24.59\%. Actual credits and deliveries gave a bound of 19.57\% versus 18.60\% uncovered. At 0, 5, and 10~dB, the corresponding bounds were 9.28\%, 9.57\%, and 15.27\%, with 7.42\%, 7.75\%, and 13.85\% uncovered. The retrospective bound held at every replay prefix.

We compared the proposed schedule with offline even spacing on the same link traces, matching transmission counts by stream and packet length. With timely delivery, uncovered weight at omitted instants was 6.96\% and 14.24\%, respectively. At 15~dB these shares rose to 18.60\% and 26.35\%. The increases differed by only 0.47 percentage points. The immediate loss of weight in transmitted reports that missed the deadline was separate and amounted to 49.91\% and 44.96\% at 15~dB.

On an Intel Core i9-12900, one Python 3.12 process took a median of 13.01~ms per frame for host identification, scheduling and serialization on validation and 9.14~ms on transfer. The 95th percentiles were 18.59 and 12.35~ms. With host scores available, median times fell to 0.95 and 0.53~ms. We rotated the order of the timed policies at each instant and included silent frames. Timings exclude preprocessing, file access, detection, transmission and receiver computation.

\section{Discussion and Limitations}
With the original format, historical reuse saves bytes across all eight recordings and 16 simulated scenes (Table~\ref{tab:geometry} and Fig.~\ref{fig:groupreuse}). If a budget shortfall or reservation prompts transmission at the first opportunity, a matched detection keeps its allowance for the second. Both selected and reinstated reports can add false positives (Table~\ref{tab:impact}). Uncovered weight alone cannot establish missed detections or link reliability. The violation rates in Table~\ref{tab:policies} measure how often the worst-case net omission cost exceeds the shared budget in~\eqref{eq:budget}. They do not estimate packet loss or missed detection rates.

Our post hoc paired permutation test on validation~\cite{permute} assumes exchangeable policy labels within each recording under the null. We swapped labels for all clips and front ends in a recording together and recomputed pooled AP. Twelve controls yielded 24 AP comparisons. Four matched the proposed byte counts by design, leaving eight traffic comparisons. With eight recordings, the smallest possible two-sided $p$ is $1/128$, above the first threshold of $0.05/32$ in \source{https://ies.ed.gov/ncee/2025/01/20084018-pdf\#page=22}{Holm's step-down procedure}. The minimum adjusted $p$ was 0.25. This test cannot establish equivalence. Comparisons with Full, no historical reuse, whole-report accounting, both pacing controls and calibrated Equal are descriptive and outside this family.

Both datasets informed development. Field calibration and independent evaluation require fixed policies, new synchronized recordings, packet timestamps, and persistent vehicle identifiers to track repeated misses.

\section{Conclusion}
We cap cumulative credit per unconfirmed detection. With two opportunities and one-to-one matching, we compute the exact worst-case net cost for a fixed history. With the original format, our timing heuristic cuts attempted application-layer bytes relative to Full by 38.47\% on V2U4Real and 32.42\% on OPV2V-Air. With timely delivery, mean \APf{} falls by 1.68 and 0.19 points. With reservation held fixed, historical reuse adds 13.87 and 11.39 points to the savings rates. Over the same two opportunities, a second draw adds 0.90 and 0.39 points.

\section*{Data and Software}
The \source{https://github.com/VjiaLi/V2U4Real}{V2U4Real repository} provides the source data and pretrained checkpoints. The transfer scans are available from \source{https://huggingface.co/datasets/Flying-Intelligence/OPV2V-Air}{OPV2V-Air}. Reproducing the detection scores also requires the sender and the vehicle-side inference pipeline.

\section*{Acknowledgment}
OpenAI's ChatGPT and Codex assisted with algorithm development, mathematical derivations, code, experiment execution, analysis, figures, and manuscript drafting.

\bibliographystyle{IEEEtran}
\IEEEtriggeratref{19}
\begingroup
\setlength{\emergencystretch}{1.5em}
\bibliography{ref}
\endgroup
\end{document}